\ifdefined\pdfminorversion\pdfminorversion=7\relax\fi
\documentclass[aps,prl,reprint,twocolumn,floatfix,amsmath,amssymb,nofootinbib,nobibnotes]{revtex4-2}
\usepackage[T1]{fontenc}
\usepackage{lmodern}
\usepackage[nopatch=eqnum]{microtype}
\usepackage{graphicx}
\usepackage{booktabs}
\usepackage[hidelinks]{hyperref}
\hypersetup{pdftitle={Network Analysis of the Configuration Space of Penrose Tiling Quasicrystals with Phason Flips},pdfauthor={Han Xie and Yilong Han}}

\begin{document}

\title{Network Analysis of the Configuration Space of Penrose~Tiling~Quasicrystals~with~Phason~Flips}
\author{Han Xie}
\author{Yilong Han}
\email{yilong@ust.hk}
\affiliation{Department of Physics, Hong Kong University of Science and Technology, Clear Water Bay, Hong Kong, China}

\begin{abstract}
Aperiodic tilings such as Penrose tilings are prototypical models of quasicrystals. A tiling's configuration space---all legal arrangements connected by local phason flips---is exponentially large in the number of tiles, so its global structure has been difficult to resolve. Here we propose a general method: exhaustively enumerate all configurations and phason flips of a small tiling so that its complete configuration space maps to a complex network, where each node represents a configuration and each edge represents a phason flip connecting two configurations. Network analysis tools can then be used to characterize configuration spaces, and the observed features can guide theoretical proofs of their existence in the large-system limit. We illustrate the method using 65 Penrose-tiling quasicrystals containing $62$ to $1.68\times10^7$ configurations. The analysis robustly reveals a dual-Gaussian signature (Gaussian degree distributions and Gaussian adjacency spectra), together with small-world behavior, fractal and community structures, and suppressed Laplacian gaps. We further show theoretically that this dual-Gaussian form, not previously highlighted for other network or matrix ensembles, holds in the large-system limit. The networks contain strongly modular communities linked by sparse inter-community connections, and the corresponding entropy basins and barriers are quantified. Different communities correspond to distinct phason-active patterns in real space. This network approach provides a framework for quantitatively studying the configuration space of quasicrystals and other discrete systems, with the potential to yield analytical results for exponentially large state spaces in many-particle systems.
\end{abstract}

\maketitle

\begin{figure}[!t]
\centering
\includegraphics[width=\columnwidth]{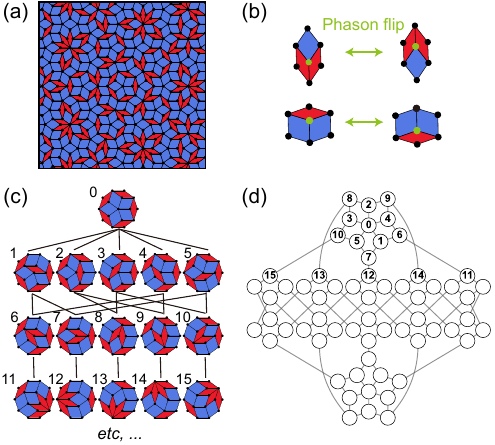}
\caption{Penrose tiling configuration-space construction. (a) A Penrose tiling composed of thin (red) and thick (blue) rhombi. (b) The two types of elementary phason flips, in which a central vertex shifts between two locally allowed positions, visually resembling the addition or removal of a cube. (c) Starting from configuration 0, phason flips generate the numbered configurations, which correspond to nodes in (d). (d) Complete configuration-space network for the small system in (c), containing 62 nodes and 100 edges. The network preserves the fivefold rotational symmetry of the Penrose tiling.}
\label{Fig1}
\end{figure}

Quasicrystals are solids with long-range orientational order but no translational periodicity, exhibiting sharp Bragg diffraction peaks. Their aperiodic order gives rise to unusual thermal, mechanical, and optical properties---such as low thermal conductivity, high hardness, and complete photonic band gaps---making them important across physics, chemistry, materials science, photonics, and soft matter, and relevant to disordered materials with high configurational degeneracy and rugged free-energy landscapes~\cite{shechtman1984metallic,levine1984quasicrystals,steinhardt1987physics,man2005experimental,li2025hierarchical,zu2017forming,je2021entropic,gao_direct_2025,lifshitz2007soft,roichman2005holographic}. These solids can be described by aperiodic tilings. The number of legal configurations of a tiling grows exponentially with the number of tiles. At low temperatures, one configuration transforms into another through local phason flips. For example, in the prototypical Penrose tiling [Fig.~\ref{Fig1}(a)]~\cite{penrose1978pentaplexity}, the central vertex of a hexagon hops to a new position while its six neighbors remain fixed, producing another legal tiling configuration [Fig.~\ref{Fig1}(b)]. An elementary phason flip involves only one atom in the central vertex shown in Fig.~\ref{Fig1}(b), and therefore has a low energy barrier; consequently, phason flips play a central role in quasicrystal thermodynamics and kinetics at low temperatures where defects and phonon vibrations are neglected~\cite{de2012phonons,steinhardt1987physics}, i.e., when modeled as a tiling. Individual phason flips remain unresolved in atomic and molecular systems, whereas colloidal quasicrystals allow collective tile rearrangements to be visualized~\cite{wang_brownian_2018}.

The set of configurations, together with the elementary moves that connect them, forms a huge configuration space. Across many systems, conventional approaches either sample a tiny fraction of this space via Monte Carlo, or via rare-event searches~\cite{barkema1996event}, map continuous potential- or free-energy landscapes of atomic clusters and folding proteins into coarse-grained networks of local energy minima or conformational basins~\cite{wales1998archetypal,doye2002network,rao2004protein,gfeller2007complex}, or extract macroscopic overlap statistics via replica and cavity methods~\cite{edwards1975theory,mezard1987spin}, without resolving exact microstate-level connectivity. By contrast, exact microstate-level network mapping---previously applied to short discrete lattice polymers~\cite{scala2001small}, frustrated spin systems~\cite{han2009phase,han2010phase,cao2015ground,peng2011self,le2026energy,le2026phasespace} and lattice gases~\cite{peng2011self}---captures the complete connectivity of discrete state spaces, yet has not been applied to quasicrystals.

Here, we map the configuration space of a quasicrystalline tiling onto a network, where each node represents a tiling configuration and each edge represents a phason flip connecting two configurations. In the strain-free model studied here, every legal configuration has the same energy. Because the configuration count grows rapidly with system size, exact enumeration is feasible only for small tilings; nevertheless, the resulting networks contain $10^2$--$10^7$ nodes, a range sufficient for general network features to emerge.

We illustrate this approach using the Penrose tiling, a two-dimensional (2D) tiling composed of two types of rhombi with fivefold rotational symmetry [Fig.~\ref{Fig1}(a)]. It has served as a model system for structural, electronic, topological, and magnetic phenomena~\cite{levine1984quasicrystals,huang2018quantum,shi2018frustration,flicker2020classical}, yet its configuration space has not been systematically explored. We investigate four aspects of these networks: (i) degree (local-connectivity) distributions and adjacency spectra; (ii) global accessibility via path lengths and fractal scaling; (iii) modular organization via community detection; and (iv) dynamical consequences via the Laplacian spectral gap and random walks.

\textit{Configuration-space network construction.---} Penrose tilings have two elementary phason flips [Fig.~\ref{Fig1}(b)], which define a connection (edge) between two real-space configurations. Sequences of such flips form paths of multiple edges. Starting from an initial configuration, repeatedly applying flips generates the configurations shown in Fig.~\ref{Fig1}(c). The flips are reversible, so the configuration network has no directed edges. For planar random rhombus tilings of simply connected regions with fixed boundaries, elementary flips connect all the admissible configurations~\cite{Kenyon1993} (see SI, Appendix C). Breadth-first search (BFS; see SI, Appendix B) enumerates all configurations reachable from an initial one, producing the complete network in Fig.~\ref{Fig1}(d). The system evolves by random phason flips, i.e., a random walk on the configuration-space network shown in Movie~S1.

For large systems, the total number of configurations follows $\Omega\sim\exp(cN_{\mathrm{total}})$, where $N_{\mathrm{total}}$ is the number of tiles and $c$ is the configurational entropy per tile (or random-tiling entropy constant), which depends on the boundary condition~\cite{widom2005randomII}. The configuration space reaches approximately $10^7$ nodes and $10^8$ edges at $N_{\mathrm{total}}=40$, making exact enumeration computationally demanding. We consider 65 systems with $N_{\mathrm{total}}$ ranging from $10$ to $45$, whose network node counts $\Omega$ range from $62$ to $16{,}832{,}230$. Table~\ref{Table1} lists five representative systems. Although $c$ depends on boundary conditions, the data across all 65 systems collapse onto a single exponential growth curve (Fig.~\ref{FigS_entropy}), indicating that $c$ is relatively insensitive to the fixed boundary shapes studied here. The fitted growth coefficient is $c=0.413$ (Fig.~\ref{FigS_entropy}), close to the large-system estimate of $c=0.410$ for tilings with fixed regular decagonal boundaries~\cite{destainville2006numerical} and smaller than the unconstrained tiling ensemble value $c=0.495$~\cite{chen1988configurational}.

\begin{table*}[!t]
\centering
\caption{Five representative rotationally symmetric Penrose systems and their network parameters: tile counts $(N_{\mathrm{thin}},N_{\mathrm{thick}},N_{\mathrm{total}})$, graph properties ($\Omega$, $E$), fractal dimensions (box-covering $D_b$, cluster-growing $D_c$), mean shortest-path length of the networks $L^{\mathrm{P}}$ and of degree-preserving null networks $\langle L^{\mathrm{N}}\rangle$, and community measures (modularity $Q$, community number $N_c$, median community conductance $\tilde{\varphi}$) evaluated at resolution parameter $\gamma=1$.}
\label{Table1}
\small
\renewcommand{\arraystretch}{1.18}
\setlength{\tabcolsep}{0pt}
\begin{tabular*}{\textwidth}{@{\extracolsep{\fill}}lccccc@{}}
\toprule
&
\begin{tabular}{@{}c@{}}
system 1\\[-2pt]
\includegraphics[width=0.105\textwidth]{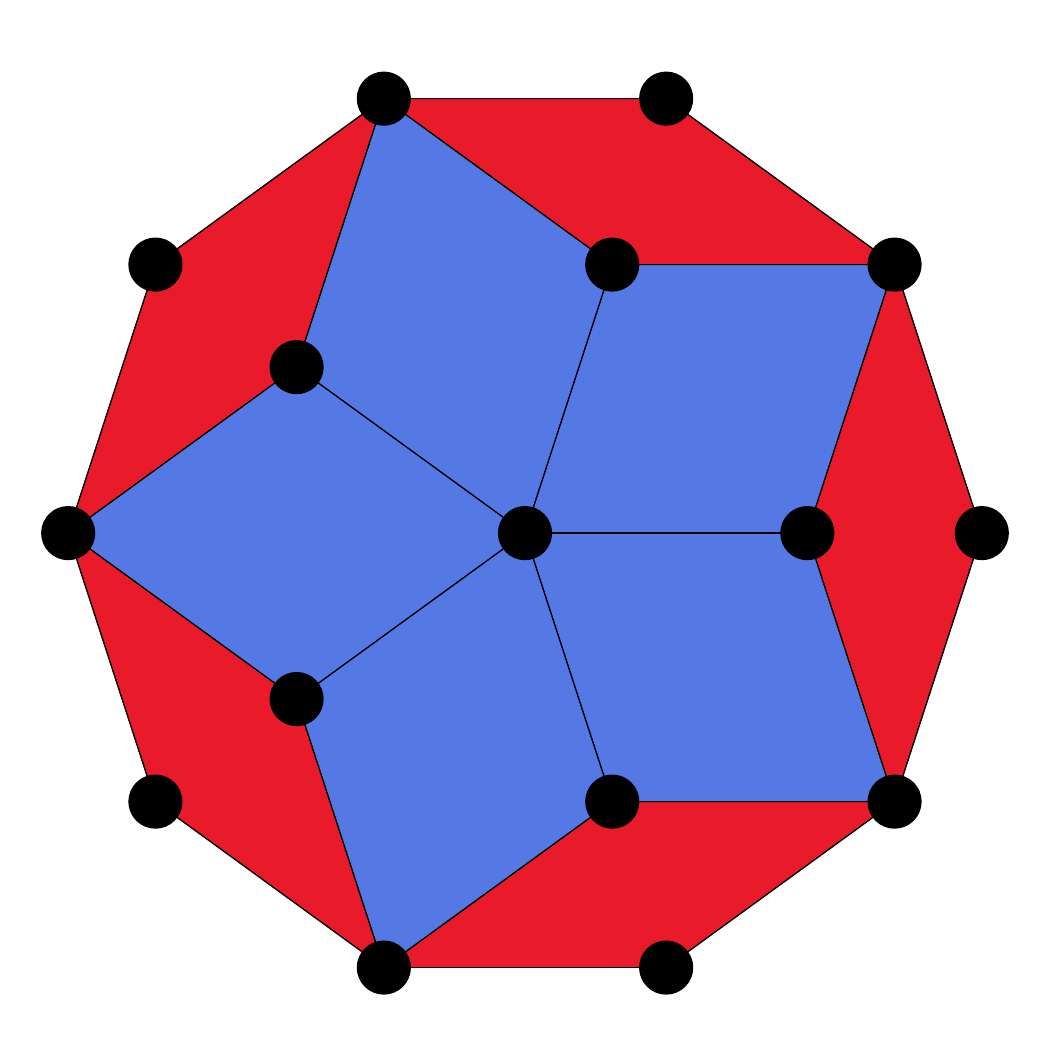}
\end{tabular}
&
\begin{tabular}{@{}c@{}}
system 2\\[-2pt]
\includegraphics[width=0.105\textwidth]{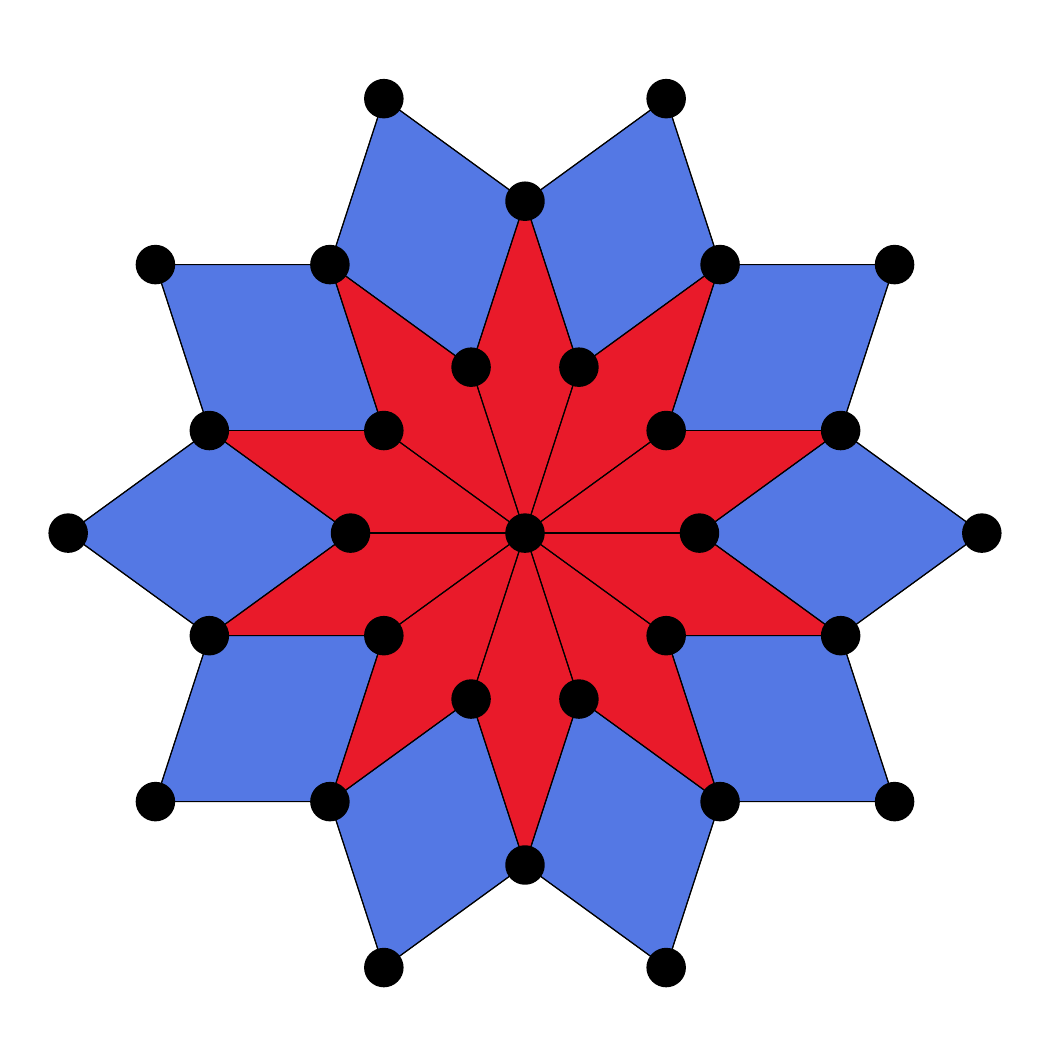}
\end{tabular}
&
\begin{tabular}{@{}c@{}}
system 3\\[-2pt]
\includegraphics[width=0.105\textwidth]{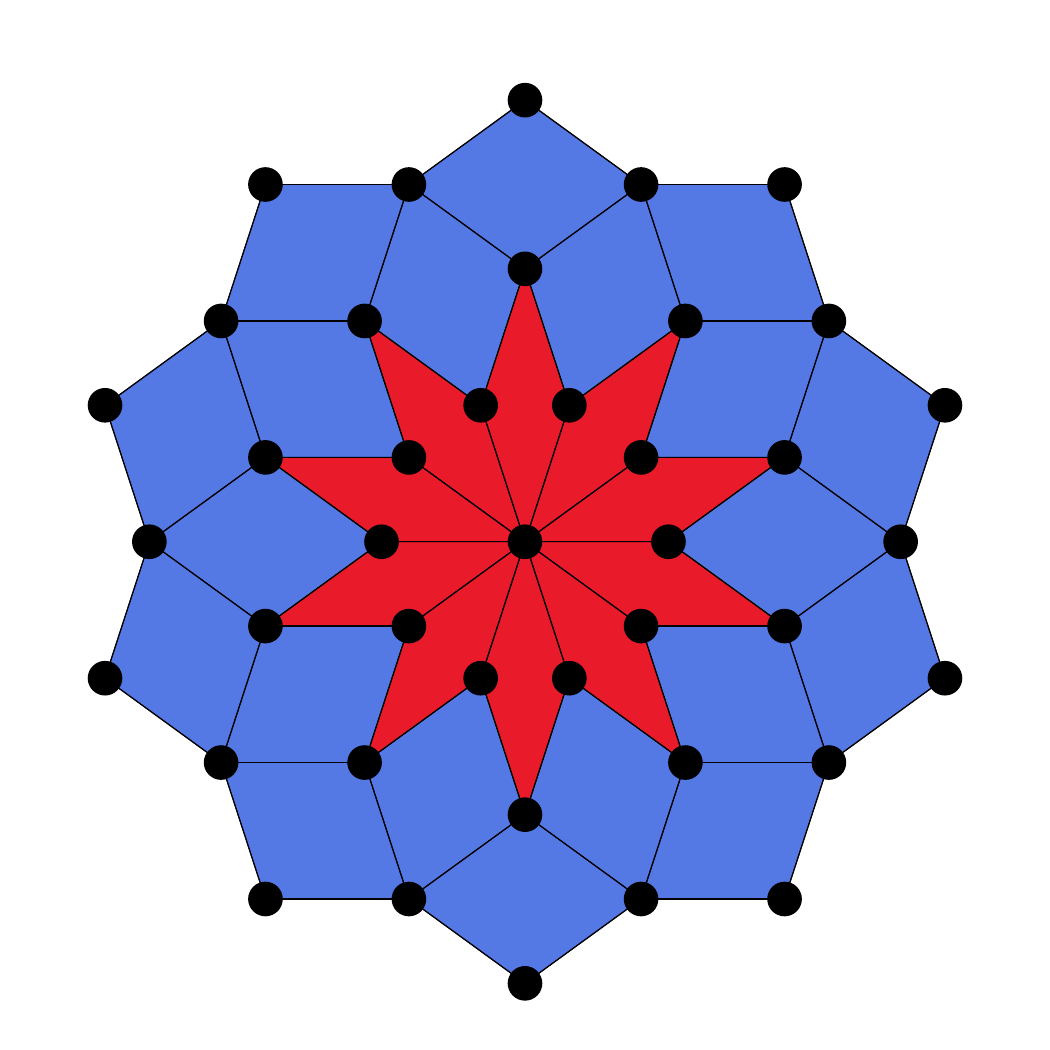}
\end{tabular}
&
\begin{tabular}{@{}c@{}}
system 4\\[-2pt]
\includegraphics[width=0.105\textwidth]{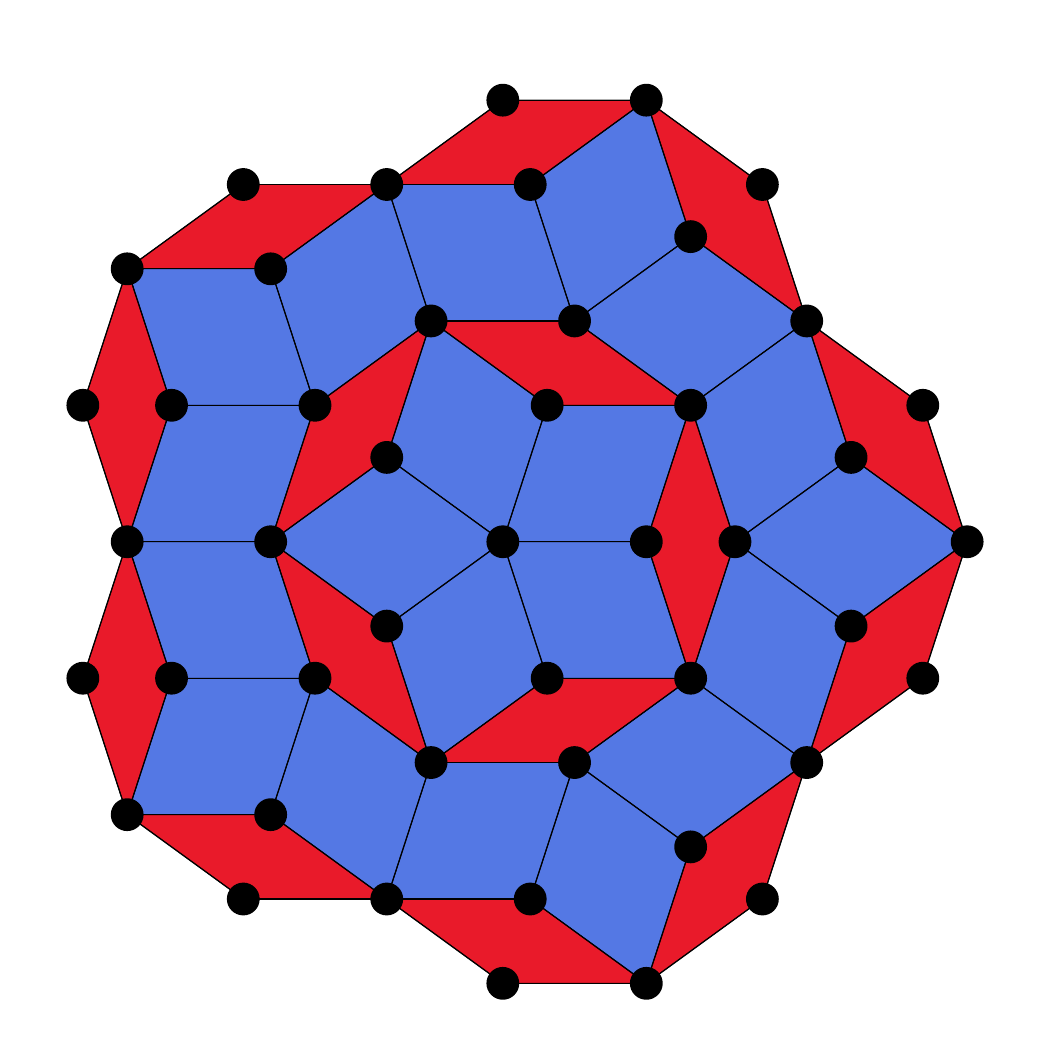}
\end{tabular}
&
\begin{tabular}{@{}c@{}}
system 5\\[-2pt]
\includegraphics[width=0.105\textwidth]{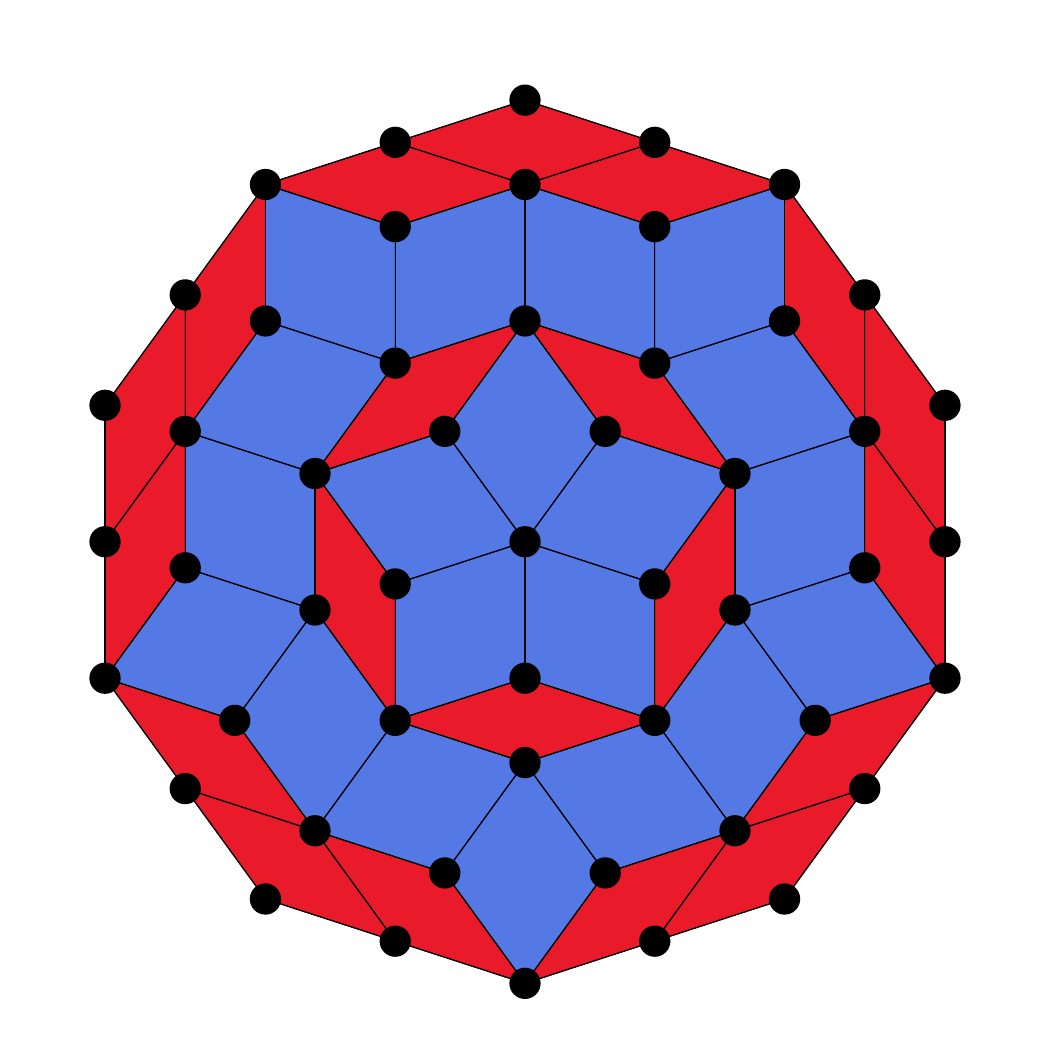}
\end{tabular}
\\
\midrule
$N_{\mathrm{thin}}\,|\,N_{\mathrm{thick}}\,|\,N_{\mathrm{total}}$ & $5\,|\,5\,|\,10$ & $10\,|\,10\,|\,20$ & $10\,|\,20\,|\,30$ & $15\,|\,20\,|\,35$ & $20\,|\,20\,|\,40$ \\
Node number $\Omega$ & 62 & 123 & 32,262 & 1,799,806 & 16,832,230 \\
Edge number $E$ & 100 & 340 & 142,730 & 9,759,020 & 99,036,240 \\
Fractal dimension $D_b\,|\,D_c$ & $1.62\,|\,1.30$ & $2.56\,|\,1.47$ & $3.80\,|\,3.11$ & $4.22\,|\,4.10$ & $4.73\,|\,4.50$ \\
$L^{\mathrm{P}}\,|\,\langle L^{\mathrm{N}}\rangle$ & $5.08\,|\,3.79$ & $4.03\,|\,2.99$ & $11.69\,|\,5.10$ & $19.58\,|\,6.44$ & $26.44\,|\,7.99$ \\
$Q\,|\,N_c\,|\,\tilde{\varphi}$\quad ($\gamma=1$) & $0.65\,|\,7\,|\,0.23$ & $0.51\,|\,7\,|\,0.35$ & $0.75\,|\,15\,|\,0.17$ & $0.80\,|\,23\,|\,0.15$ & $0.83\,|\,31\,|\,0.14$ \\
\bottomrule
\end{tabular*}
\end{table*}

\begin{figure}[!t]
\centering
\includegraphics[width=\columnwidth]{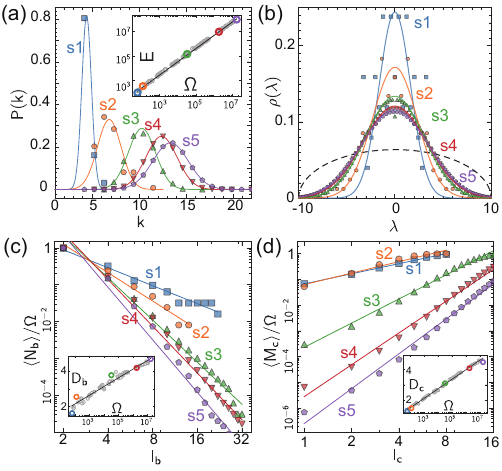}
\caption{Basic properties of configuration-space networks. Colored symbols denote systems s1--5 throughout; gray dots in the insets denote the other 60 systems. (a) Degree distribution $P(k)$ with Gaussian fits; the inset shows the edge number $E$ versus the node number $\Omega$, with the fit $E\sim\Omega^{1.09}$. (b) Adjacency spectrum $\rho(\lambda)$. Spectra for s1--3 are obtained by direct diagonalization and those for s4--5 by SLQ~\cite{ubaru2017fast}. Solid curves are Gaussian fits; the dashed curve is the Wigner semicircle, the reference spectrum for dense random matrices (equivalently, dense random networks). (c) Box-covering analysis: normalized box number $\langle N_b\rangle/\Omega$ versus box size $l_B$, with fitted slopes defining the effective dimension $D_b$. Inset: $D_b(\Omega)$. (d) Cluster-growing analysis: normalized cluster mass $\langle M_c\rangle/\Omega$ versus graph distance $l_c$, with fitted slopes defining the effective dimension $D_c$. Inset: $D_c(\Omega)$. Values of $D_b$ and $D_c$ are listed in Table~\ref{Table1}.}
\label{Fig2}
\end{figure}

\textit{Basic network properties.---} The configuration-space network has $\Omega$ nodes (i.e., configuration-space volume) and $E$ edges. The degree $k_i$ is the number of edges incident on node $i$. For our networks, $k_i$ is also the number of flippable vertices in configuration $i$. Across the 65 systems, $\Omega$ and $E$ span $10^2$--$10^7$ and $10^2$--$10^8$, respectively (Table~\ref{Table1}). An empirical fit gives $E\sim\Omega^{1.09}$ [inset of Fig.~\ref{Fig2}(a)], indicating that the mean network degree increases slowly with network size: $\bar{k}\equiv 2E/\Omega\sim\Omega^{0.09}$.

The degree distribution $P(k)$ is a basic network property used to classify networks. It is Gaussian-like for all our systems [Fig.~\ref{Fig2}(a)], in contrast to the Poisson degree distribution of Erd\H{o}s--R\'{e}nyi random graphs~\cite{newman2018networks} and to the power-law degree distributions of scale-free networks~\cite{barabasi1999emergence}. The Gaussian form can be explained by the central limit theorem (CLT) as follows. A Penrose tiling can be viewed as a 5D stack of cubes, and an elementary phason flip corresponds to adding or removing a cube; the flip affects only the flippability of cubes in contact with the flipped cube, i.e., it is short-ranged. Writing $k_i=\sum_j X_j$, where $X_j=1$ if site $j$ is flippable and $0$ otherwise, $k_i$ is a sum of indicator variables $X_j$ whose direct correlations vanish beyond the finite contact range. In a large system, two randomly chosen flippable cubes are almost never in direct contact, and correlations decay rapidly with distance. Under this weak-dependence condition, the CLT applies, so $k_i$ follows a Gaussian distribution in the large-system limit.

Beyond degree statistics, the network is represented by its adjacency matrix $A$, with $A_{ij}=1$ if node $i$ connects directly to $j$, and $A_{ij}=0$ otherwise (including $i=j$). Since the network is undirected, $A$ is symmetric, and its eigenvalues are real. The eigenvalue distribution, i.e., the spectral density $\rho(\lambda)=\Omega^{-1}\sum_i \delta(\lambda-\lambda_i)$, is Gaussian-like for all systems [Fig.~\ref{Fig2}(b)]. This Gaussian distribution can be derived as follows~\cite{han2009phase}. The $q$th spectral moment is $M_q=\Omega^{-1}{\mathrm{Tr}}(A^q)$. In spectral graph theory, $(A^q)_{ii}$ counts the number of closed walks of length $q$ from node $i$: sequences of $q$ flips that start and end at configuration $i$, with repetitions allowed. $M_q$ averages this count over all configurations. For a 5D stack of cubes, whenever a cube is added/removed, it must be removed/added back to restore the original stacking configuration. Thus the network is bipartite: all closed walks have an even number of steps, so all odd moments vanish exactly and $\rho(\lambda)$ is symmetric about 0. Phason flips are short-ranged~\cite{destainville_flip_2002}; the stacking picture makes this intuitive: a cube flip affects only the flippability of its neighboring cubes. In a closed walk of $2n$ steps, the $n$ flip-reverse pairs are distributed over the system; in the large-system limit, the probability that any two pairs fall within their finite correlation range vanishes, so the pairs are independent. The number of ways to arrange $2n$ steps into $n$ pairs is $(2n-1)!!$. Each flip-reverse pair contributes approximately $\bar{k}$ choices, since typical configurations approach a limiting stacking surface (limit shape) in the large-size limit~\cite{kenyon2007limit}, so $k_i$ concentrates around its mean $\bar{k}$. For these uncorrelated flips, the number of even-step closed walks is $M_{2n}\simeq(2n-1)!!\,\bar{k}^{\,n}$. In the large-system limit, these match the moments of a Gaussian distribution; thus, the limiting spectrum is Gaussian.

Compared with the semicircular spectrum of random networks~\cite{wigner1955characteristic} [Fig.~\ref{Fig2}(b)], a Gaussian $\rho(\lambda)$ has a higher peak at $\lambda=0$ and heavier tails at large $|\lambda|$. The prominent peak at $\lambda= 0$ reflects a vast degeneracy of topologically redundant configurations, such as low-degree leaves sharing common neighbors, analogous to the many degenerate zero modes of star graphs~\cite{dorogovtsev2003spectra}. The heavy tails reflect high-degree hubs in the network, i.e., configurations with many available phason flips, which random networks with semicircular spectra lack. Together, these spectral features reveal rich multi-step walk degeneracy and higher-order structural heterogeneity relative to random graphs.

\begin{figure*}[!t]
\centering
\includegraphics[width=\textwidth]{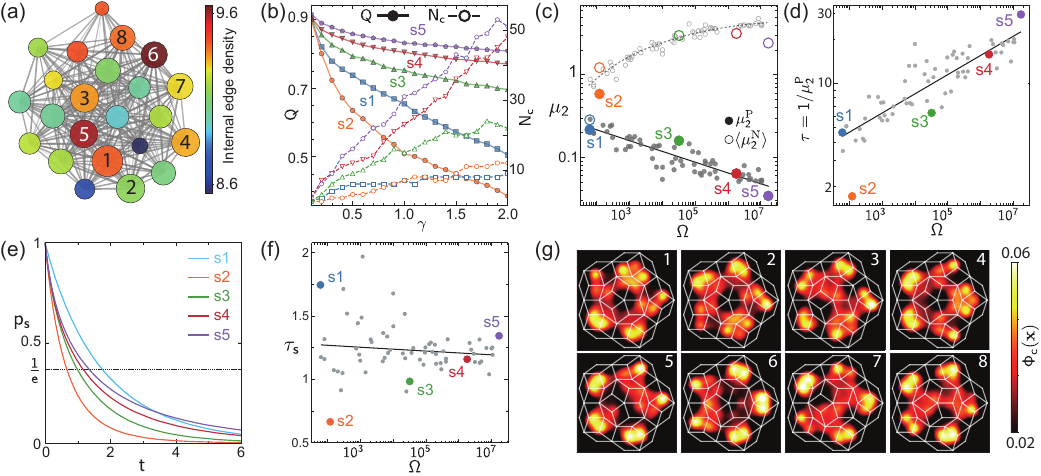}
\caption{Community structures and slow dynamics in configuration-space networks and real space. (a) Coarse-grained community graph for s4 at $\gamma=1$, depicting an effective entropy landscape. Coarse-grained nodes denote communities; their sizes and colors indicate configuration count (valley size) and within-community edge density, respectively. Edge widths are proportional to inter-community flip density. Node colors and edge widths jointly determine the effective barrier height between valleys. Labels correspond to the 8 communities shown in (g). (b) Modularity $Q$ (solid symbols) and community count $N_c$ (open symbols) versus resolution parameter $\gamma$. (c) Spectral gap $\mu_2$ versus $\Omega$. Solid symbols: $\mu_2^{\mathrm{P}}$ for the configuration-space network. Open symbols: $\langle \mu_2^{\mathrm{N}}\rangle$, averaged over degree-preserving null networks. The solid line is the fit $\mu_2^{\mathrm{P}}\sim\Omega^{-0.13}$. (d) Inverse Laplacian gap $\tau(\Omega)$ with the fit $\tau\sim\Omega^{0.13}$ (i.e., $\tau\sim e^{0.13cN_{\mathrm{total}}}$ since $\Omega\sim e^{cN_{\mathrm{total}}}$). (e) Survival probability $p_s(t)$ within the initial community for systems 1--5. The community first-escape time $\tau_s$ is defined by $p_s(\tau_s)=1/e$ (horizontal line). (f) $\tau_s$ versus $\Omega$. The solid line is the power-law fit $\tau_s\simeq 1.30\,\Omega^{-0.0053}$ to the 60 systems (gray dots). Time is measured in units where each allowed flip has unit rate. (g) Real-space phason-activity maps $\Phi_c(\mathbf{x})$, i.e., the kernel-interpolated occupancy fluctuation field, for the eight largest communities of s4 [Fig.~\ref{Fig3}(a); see SI, Appendix G]. Bright regions indicate high occupancy fluctuations; labels correspond to the communities in (a).}
\label{Fig3}
\end{figure*}

\textit{Fractal structure.---} Whether a network is a fractal can be tested using standard box-covering and cluster-growing analyses~\cite{song2005self}, which reflect global and local structure, respectively. For a self-similar network, the number of boxes needed to cover it scales as $\langle N_b\rangle/\Omega\sim l_B^{-D_b}$, where $l_B$ is the maximum graph distance (shortest-path length between the farthest nodes) within a box. In the cluster-growing method, the cluster mass scales as $\langle M_c\rangle/\Omega\sim l_c^{D_c}$, where $l_c$ is the graph distance from a randomly selected seed node. Both methods reveal power-law scaling of $\langle N_b\rangle$ and $\langle M_c\rangle$ for the five systems [Fig.~\ref{Fig2}(c,d)], showing fractal-like scaling over the accessible range. In networks with strong community structure and hubs, $D_b$ generally exceeds $D_c$, because box covering must cross sparse inter-community links, whereas cluster growth expands mainly within communities. Both $D_b$ and $D_c$ increase approximately linearly with $\log\Omega$ [insets of Fig.~\ref{Fig2}(c,d)].

\textit{Small-world property.---} The global connectivity is characterized by the mean shortest-path length $L\equiv2[\Omega(\Omega-1)]^{-1}\sum_{i<j}d_{ij}$, where $d_{ij}$ is the graph distance (i.e., the shortest-path length) between nodes $i$ and $j$. Table~\ref{Table1} lists $L^{\mathrm{P}}$ for the Penrose networks and $\langle L^{\mathrm{N}}\rangle$ averaged over 20 degree-preserving null networks per system. These null networks are generated by random edge rewiring that preserves each node's degree and the total edge count (see SI, Appendix E)~\cite{maslov2002specificity}. Since configuration-space networks are bipartite and thus have no triangles (zero clustering coefficient), the usual clustering-based small-world criterion cannot be applied. We therefore use $L\lesssim \log\Omega$ as the small-world criterion~\cite{song2005self}. Both the Penrose networks and their degree-preserving null ensembles follow $L\sim \log\Omega$ (see SI, Appendix E, Fig.~\ref{FigS_L}); thus, they are all small-world networks, consistent with earlier findings for short lattice polymers~\cite{scala2001small}. However, $L^{\mathrm{P}}>\langle L^{\mathrm{N}}\rangle$ (see SI, Appendix E, Fig.~\ref{FigS_L}), indicating that the configuration space is more heterogeneous and has fewer long-range shortcuts than the randomized null networks.

\textit{Community structure.---} Community analysis reveals densely connected modules and provides a way to coarse-grain large networks to a desired scale. For configuration-space networks, the community structure reflects the entropy landscape: densely connected modules are basins, and their sparse connections represent barriers. For complex networks, communities are identified by maximizing the generalized modularity
\begin{equation}
Q=\frac{1}{2E}\sum_{ij}\left[A_{ij}-\gamma \frac{k_i k_j}{2E}\right]\delta(c_i,c_j),
\end{equation}
where $c_i$ is the community label and $\gamma>0$ is a resolution parameter controlling community granularity~\cite{newman2006modularity}. Positive $Q$ means that the number of edges within communities exceeds random expectations, and larger $Q$ indicates stronger community structure.

Because exact modularity maximization is computationally intractable for the large systems 3--5, we use the scalable Parallel Louvain Method (PLM) across all systems~\cite{staudt2016networkit}. We adopt the standard baseline $\gamma=1$, which recovers the Newman--Girvan modularity~\cite{newman2006modularity}. This yields $Q\in [0.51,0.83]$ for systems 1-5, well above the value $Q\simeq 0.3$ typically taken as evidence of significant community structure~\cite{clauset2004finding}, indicating strong modularity. The coarse-grained graph for system 4 is visualized in Fig.~\ref{Fig3}(a). The pronounced community structure is further confirmed by the low median community conductance $\tilde{\varphi}$ (the fraction of edges leaving a community; e.g., $\tilde{\varphi}=0.15$ for system 4 in Table~\ref{Table1}; see SI, Appendix D.3), indicating dense intra-community connectivity and sparse inter-community links. For larger systems in Table~\ref{Table1} (systems 2--5), $Q$ increases and $\tilde{\varphi}$ decreases with system size, consistently indicating stronger modularity and clearer community separation in larger systems. Similar modular configuration-space networks have been observed in spin-glass systems~\cite{cao2015ground}, suggesting that both Penrose quasicrystals and glassy systems share a common topological feature of highly fragmented landscape partitioning.

To test the sensitivity of these community partitions to the resolution parameter [Fig.~\ref{Fig3}(b)], we systematically vary $\gamma$. As expected, increasing $\gamma$ produces finer subdivisions, causing the total number of communities $N_c$ to rise and the modularity $Q$ to fall. These results raise the question of whether sparse inter-community connections slow random-walk diffusion across configuration space.

\textit{Diffusion on the configuration-space network.---} Physical evolution via local phason flips corresponds to a continuous-time random walk on the configuration-space network~\cite{han2009phase}, where each allowed flip occurs as an independent unit-rate Poisson process. By the additivity of independent Poisson processes, the total exit rate from configuration $i$ is $k_{i}$, so a walker waits an exponentially distributed time of mean $1/k_i$ before jumping to a neighbor $j$ with probability $A_{ij}/k_i$. Although high-connectivity hubs are visited more frequently ($\propto k_{i}$), the system stays there proportionally shorter ($\propto 1/k_i$). This reflects detailed balance and ensures ergodicity and a uniform stationary distribution. In contrast, a discrete-time walk that moves one step per successful flip (a convenient mathematical time parametrization) would bias the stationary distribution toward $k_i$ and is therefore not physical~\cite{destainville_flip_2002}.

The master equation for the probability distribution $\mathbf{P}(t)$ is $\mathrm{d}\mathbf{P}/\mathrm{d}t = -L\mathbf{P}$, governed by the graph Laplacian $L=D-A$~\cite{chung1997spectral}, where $A$ is the adjacency matrix and $D$ is the diagonal degree matrix with $D_{ii}=k_i=\sum_j A_{ij}$. Because the adjacency spectrum is Gaussian-like and the degrees are concentrated around $\bar{k}$, the bulk of the Laplacian spectrum is likewise a Gaussian centered at $\bar{k}$, whereas slow diffusive relaxation is governed by the low-lying spectral edge. Specifically, the first nonzero eigenvalue $\mu_2$ of $L$ (the algebraic connectivity or spectral gap) dictates the slowest-mode relaxation timescale, $\tau=\mu_2^{-1}$~\cite{chung1997spectral}. As $\Omega$ increases across the 65 systems, the gap ratio $\mu_2^{\mathrm{P}}/\langle\mu_2^{\mathrm{N}}\rangle$ drops by nearly two orders of magnitude [Fig.~\ref{Fig3}(c), see SI, Appendix F, Fig.~\ref{FigS3}]. Correspondingly, the global relaxation time $\tau^{\mathrm{P}} = (\mu_2^{\mathrm{P}})^{-1}$ grows with configuration-space size as $\tau^{\mathrm{P}} \sim \Omega^{0.13}$ [Fig.~\ref{Fig3}(d)], consistent with global relaxation being controlled by modular connectivity rather than by local flip availability alone. Combined with the exponential growth $\Omega \sim \exp(cN_{\mathrm{total}})$, this power-law scaling implies approximately exponential growth of $\tau$ with rhombus count within the studied size range. To our knowledge, this is the first direct determination of continuous-time global relaxation scaling under local phason flips for Penrose tilings. This rapid growth is much steeper than the polynomial mixing-time scaling established analytically for 4D-to-2D octagonal random rhombus tilings (projections of a 4D hypercubic lattice to 2D~\cite{destainville_flip_2002}) and lozenge tilings (3D cube stackings~\cite{caputo2012mixing}), consistent with the conjecture that higher-dimensional tilings enter a ``smooth'' rigid phase~\cite{linde2001ndimensional} where local flips remain ergodic while large-scale rearrangement is strongly constrained.

While $\tau$ measures global equilibration across the entire network, we also probe local trapping~\cite{rosvall2008maps,delvenne2010stability} via the community first-escape time, i.e., the time required for a walker to exit its initial community for the first time. If $b_{i}$ of the $k_{i}$ allowed flips leave the initial community, node $i$ has escape rate $b_{i}$. Starting from a random configuration, $p_s(t)$ is the survival probability that a walker has never left its initial community by time $t$ (averaged over $2.5 \times 10^5$ walkers); the first-escape timescale $\tau_s$ is defined by $p_s(\tau_s) = 1/e$ [Fig.~\ref{Fig3}(e)]. Across the 60 asymmetric systems (SI, Appendix A), $\tau_s$ depends only weakly on $\Omega$ over the range studied [Fig.~\ref{Fig3}(f); see SI, Appendix F], reflecting a near-cancellation between decreasing community conductance $\tilde{\varphi}$ and increasing mean degree $\bar{k}$.

\textit{Real-space phason activity.---} The real-space phason activity of each community $c$ is quantified using the occupancy fluctuation $\sigma_K^{(c)}=[{\mathrm{Var}}_c(\chi_K)]^{1/2}$, where $\chi_K=1$ if site $K$ is occupied and $0$ otherwise; the variance is taken over configurations within community $c$.

To visualize the spatial pattern of $\sigma_K^{(c)}$, we interpolate it onto a continuous field $\Phi_c(\mathbf{x})$ using a Gaussian kernel estimator. Figure~\ref{Fig3}(g) shows $\Phi_c$ for the eight largest communities of system 4. The active regions differ between communities, lying near the boundary in some and near the center in others. This spatial heterogeneity resembles the dynamical heterogeneity of supercooled liquids~\cite{debenedetti2001supercooled}, although here the pattern varies across communities rather than evolving in spacetime along a single trajectory. The communities also exhibit distinct, heterogeneous distributions in the 3D perpendicular space (SI, Appendix H).

\textit{Discussion.---} The global organization of quasicrystal configuration spaces remains rarely explored. By mapping the exact configuration spaces of small Penrose tilings to networks, we reveal their nontrivial structures. We observe Gaussian profiles in both the degree distributions [Fig.~\ref{Fig2}(a)] and the adjacency spectra [Fig.~\ref{Fig2}(b)]. Here, we theoretically show the Gaussian form of $P(k)$ which has not been derived previously, and account for the Gaussian adjacency spectrum via closed-walk counting~\cite{han2009phase}. These configuration-space networks---in quasicrystals as well as frustrated spin systems and lattice gases~\cite{han2009phase,han2010phase,cao2015ground,peng2011self,le2026phasespace}---feature a dual-Gaussian signature in degree distributions and spectra, a signature, to our knowledge, not reported in any other network or matrix class. Known spectral forms, such as the Wigner semicircle for dense random matrices~\cite{wigner1955characteristic} and power-law tails for scale-free networks~\cite{dorogovtsev2003spectra}, do not predict a Gaussian-like adjacency spectrum. They also differ from coarse-grained networks of local energy minima or conformational basins in continuous landscapes, which can exhibit degree distributions with power-law tails dominated by hubs corresponding to low-energy minima~\cite{doye2002network,rao2004protein}.

We observe that all configuration-space networks exhibit fractal-like power-law scaling [Fig.~\ref{Fig2}(c,d)]. The fractal analysis is motivated by two conjectures. First, in the Tsallis nonextensive statistics, long-range correlations can make entropy $S$ non-additive: dividing a system into two subsystems $A$ and $B$ does not give $S(A+B)=S(A)+S(B)$~\cite{tsallis2009introduction,cho2002}. A fractal phase space has been conjectured in long-range correlated systems~\cite{cho2002}, though concrete finite-dimensional examples remain rare~\cite{peng2011self}. Here, although the bulk configurational entropy is extensive, with $S_{\mathrm{conf}}=k_{\mathrm B}\ln\Omega\propto N$, the entropy of a fixed-boundary Penrose tiling is non-additive because fixed boundaries induce long-range structural constraints across the tiling~\cite{widom2005randomII}: the number of microstates does not factorize as $\Omega_{A+B}=\Omega_A\Omega_B$. For example, pinning an internal interface separating 6 and 4 rhombi in system 1 yields $\Omega_A = 3$ and $\Omega_B = 2$ configurations, leading to $\Omega_A \Omega_B = 6 \neq \Omega_{A+B} = 62$. Second, quasicrystalline tilings, frustrated spin systems, and glasses share local zero-energy modes that generate exponentially many degenerate configurations at low temperature. Their state spaces may therefore share similar structures. A fractal hierarchy of glass states has been discussed~\cite{berthier2016growing}, but a rigorous example has been derived only in the infinite-dimensional limit~\cite{charbonneau_fractal_2014}. Penrose tilings provide a finite-dimensional example of a fractal-like configuration space.

Community analysis coarse-grains the massive configuration-space network to a desired scale by tuning $\gamma$ [Fig.~\ref{Fig3}(b)] and maps out the entropy landscape with valleys and barriers [Fig.~\ref{Fig3}(a)]. We find that these networks exhibit strong community structures that suppress global transport. The Laplacian gap and community escape measurements [Fig.~\ref{Fig3}(c,f)] reflect distinct aspects of the dynamics: local phason flips are abundant, and the continuous-time first-escape time $\tau _{s}$ depends only weakly on system size, whereas the global relaxation time grows as $\tau\sim\Omega^{0.13}\sim e^{0.13cN}$ over the sizes studied. This difference arises because a first exit records a single crossing out of the initial community, whereas equilibration requires probability to spread across the network. The growth of the global relaxation time with system size [Fig.~\ref{Fig3}(d)], together with the modular community structure, may help explain slow, heterogeneous phason dynamics of the kind observed in scattering and model-system studies of quasicrystals~\cite{Francoual_2003,engel2010dynamics}. Such slow dynamics is commonly attributed to diffusive phason modes in strained or realistic materials~\cite{kalugin1985six,lubensky1985hydrodynamics}; our strain-free configuration-space results suggest that strain is not required for slow global relaxation. The role of connectivity here is reminiscent of entropic mechanisms for slow relaxation in glass-forming liquids~\cite{debenedetti2001supercooled}.

Analytical results for many-body state spaces have been largely restricted to counting states (i.e., state-space volume) rather than characterizing their connectivity---for example, in exactly solvable spin and tiling models such as 3D cube stackings~\cite{macmahon1916combinatory,blote1982roughening}---whereas for most tilings, including Penrose, $\Omega$ is known only numerically. The replica method gives an analytical mean-field free-energy functional but does not capture the actual connectivity of the state space~\cite{parisizamponi2010meanfield}. Using the Bethe ansatz, Lieb derived the exact residual entropy of square ice~\cite{lieb1967exact} without resolving how its configurations are connected. By contrast, our method provides the complete connectivity of the state space, albeit limited to small real-space systems. Contrary to the intuition that exponentially large networks are needed to reveal generic network features, networks with as few as $\sim 10^3$ nodes already display most of the generic features in much larger networks~\cite{han2009phase,han2010phase,cao2015ground,peng2011self}. Moreover, the features observed in small systems can guide analytical proofs of their existence in the large-system limit.

More broadly, this configuration-space-network approach can be applied to systems with discrete degrees of freedom for which an elementary move, such as phason flips, spin flip, or particle hop, can be defined. It offers a general route toward quantifying state-space topology and deriving analytical results for exponentially large state spaces in many-body discrete systems.

\textit{Author contributions.---} Y.H. designed the research; H.X. performed the computations and prepared the figures; and H.X. and Y.H. analyzed the data and wrote the manuscript.

The authors declare no competing interests.

\begin{acknowledgments}
This work was supported by the Research Grants Council of Hong Kong (Project Nos.~16301926 and C6041-24G).
\end{acknowledgments}

\clearpage
\setcounter{figure}{0}
\renewcommand{\thefigure}{S\arabic{figure}}
\renewcommand{\theHfigure}{supp.\arabic{figure}}
\setcounter{equation}{0}
\renewcommand{\theequation}{S\arabic{equation}}
\renewcommand{\theHequation}{supp.\arabic{equation}}
\section*{Supplementary Information (SI)}

\section*{Appendix A. Geometric framework of Penrose random tilings}
Penrose rhombus tilings are paradigmatic aperiodic structures that serve as a central model for quasicrystals~\cite{penrose1978pentaplexity,levine1984quasicrystals}. In the large-system limit, the thick-to-thin tile ratio approaches the golden ratio, $N_{\mathrm{thick}}/N_{\mathrm{thin}}\to\phi=(1+\sqrt{5})/2$; small systems need not satisfy this bulk relation. Their nonperiodic order can be generated either by local matching rules in the plane or by projecting a five-dimensional hypercubic lattice onto 2D space via the cut-and-project formulation~\cite{debruijn_penrose_1981a}. Only lattice points whose perpendicular-space coordinates lie within a finite region called the acceptance window are selected. In the cut-and-project picture, a phason flip corresponds to a lattice point entering or leaving the perpendicular-space acceptance window; in the equivalent stacking representation, this is viewed as adding or removing a 5D cube.

A closely related framework is de Bruijn's pentagrid method, an equivalent dual construction in which five families of parallel lines generate the Penrose tiling~\cite{debruijn_penrose_1981a,debruijn_penrose_1981b}. In this representation, the five line families have normal directions $\mathbf{e}_i=\left(\cos\frac{2\pi i}{5},\,\sin\frac{2\pi i}{5}\right),\qquad i=0,\dots,4$.

The dual graph of the pentagrid yields a rhombus tiling. In this dual mapping, line intersections correspond to individual rhombi, while the regions between the lines define the vertices of the real-space tiling. Each vertex is uniquely assigned a five-component integer de Bruijn index $K=(K_0,\ldots,K_4)\in\mathbb{Z}^5$, yielding its real-space position via $\mathbf{r} = \sum_i K_i \mathbf{e}_i$. Systems 1 and 5 have convex, regular decagonal boundaries generated from the pentagrid. Systems 2--4 have concave boundaries obtained via the cut-and-project method with a generic perpendicular-space phason offset and a circular real-space cutoff.

We determine the total number of configurations by complete enumeration because no closed-form counting formula exists for Penrose tilings under fixed boundary conditions. Exact results for the total number of configurations of rhombus tilings are available mainly for low-dimensional projections, such as 2D lozenge tilings (equivalent to three-dimensional stepped-surface or cube-stacking, antiferromagnetic Ising spins on the triangular lattice or plane partitions) and 1D lattice gases (equivalent to 2D square stacking or integer partitions)~\cite{peng2011self}. In these cases, the geometric constraints often admit exact height-function, non-intersecting-path, or determinantal formulations~\cite{Kenyon1993,destainville2001fixed}, making exact state counting and asymptotic entropy calculations tractable. For higher-codimension projections such as 4D$\rightarrow$2D octagonal tilings and 5D$\rightarrow$2D decagonal Penrose tilings, such planar reductions are generally absent: the acceptance-window constraints live in a higher-dimensional internal space, and no universal determinant or path formula is available for the finite boundaries studied here. Previous studies of fixed-boundary random rhombus tilings have employed combinatorial counting~\cite{destainville2001fixed} and Monte Carlo sampling based on single phason flips~\cite{destainville_flip_2002}. Here we enumerate all configurations and record every allowed single-flip transition.

In addition to the five symmetric systems in Table~\ref{Table1}, we studied 60 systems with asymmetric boundaries. We extracted each candidate patch from a large Penrose tiling using a circular window placed away from the parent boundary, trimming any isolated protrusions to keep the system compact and hole-free. Breadth-first search (BFS) calculations enumerate the complete configuration spaces of systems with distinct boundaries. The systems are then grouped by their total node counts $\Omega$ into the five ranges $[62,10^3)$, $[10^3,10^4)$, $[10^4,10^5)$, $[10^5,10^6)$, and $[10^6,\infty)$. We select 12 systems from each range to sample $\Omega$ approximately uniformly on a logarithmic scale. Nine of the 60 selected systems contain more than 40 rhombi, yet each has fewer configurations than system 5 with 40 rhombi (Fig.~\ref{FigS_entropy}).

\section*{Appendix B. Network construction}

For a fixed boundary, each valid Penrose tiling configuration is mapped to a unique node in the configuration-space network. Each configuration is stored as a sorted list of its 5D vertex indices $K \in \mathbb{Z}^5$, so the same tiling always produces the same representation regardless of the order in which phason flips generated it. Rhombi are encoded as sorted sets of the vertex indices defined in Appendix A. This representation prevents duplicate counting when the same configuration is reached through different flip sequences.

The configuration space is constructed using a deterministic BFS algorithm. Starting from an initial valid tiling configuration $a$, the algorithm systematically scans all local environments for vertices compatible with a phason flip. A proposed flip is accepted only if the resulting configuration preserves the fixed boundary, contains no overlapping rhombi, maintains the allowed Penrose edge orientations, and represents a legally matching tiling. Each accepted generated configuration is uniquely identified; previously unvisited configurations are appended to the BFS queue as new nodes, while for previously visited configurations only the edge is recorded. For example, if phason flips from node $a$ generate new configurations $b$ and $c$, these are queued and the edges $(a,b)$ and $(a,c)$ are recorded. When $b$ is later processed, it may generate the existing configuration $c$ alongside a new configuration $d$. Because $c$ has already been discovered, only the edge $(b,c)$ is logged, while $d$ is appended to the queue. If $d$ later generates the initial configuration $a$ and a new configuration $e$, the edge $(d,a)$ is recorded without re-queuing $a$, and $e$ is added to the queue. The search terminates when the queue is empty. In practice, the computational bottleneck stems from the exponential growth of the number of configurations $\Omega$ (with which memory usage scales linearly), rather than from the BFS algorithm itself (whose CPU time scales with the number of attempted flips during the search). System 5 had the largest configuration space among the 65 systems, with $16{,}832{,}230$ configurations.

\section*{Appendix C. Multiplicity and ergodicity validations}

\begin{figure}[!tbp]
\centering
\includegraphics[trim=41 39 20 29,clip,width=\columnwidth]{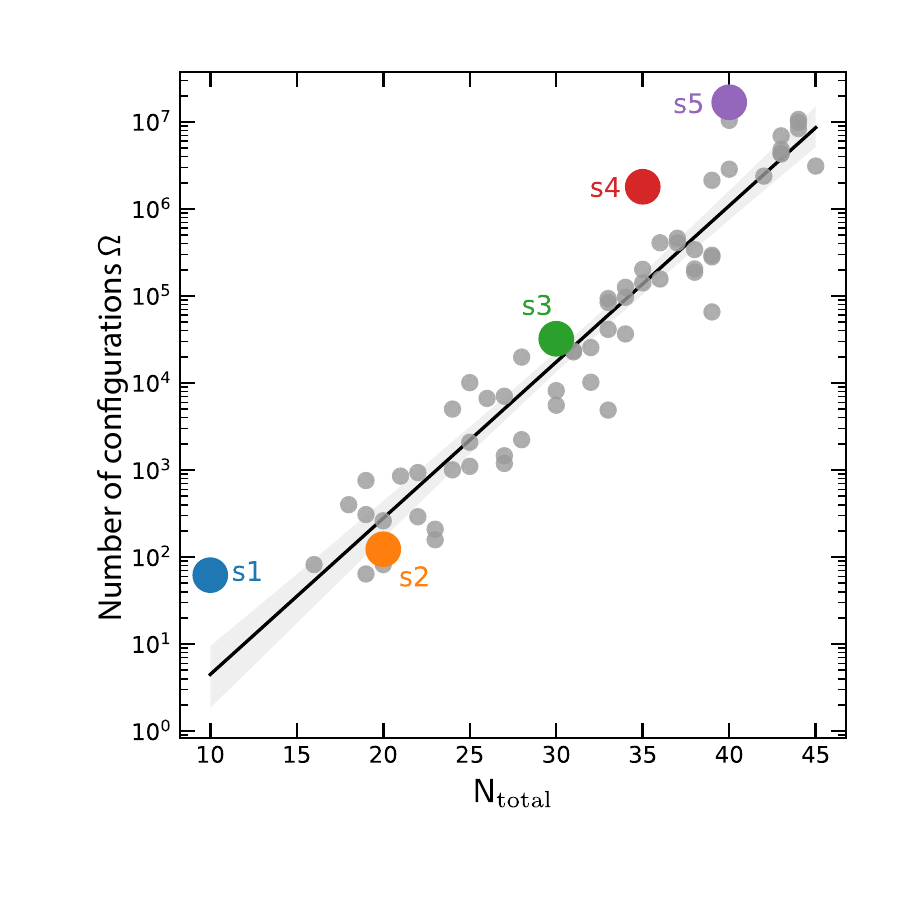}
\caption{Configuration multiplicity $\Omega$ versus the total number of rhombi $N_{\mathrm{total}}$ for all 65 systems. Colored symbols represent the five symmetric systems s1--s5 (10--40 rhombi). Gray dots represent the 60 asymmetric systems (16--45 rhombi). The shaded gray band denotes the standard deviation. The line is a fit $\Omega=A\exp(c N_{\mathrm{total}})$, with configurational entropy per tile $c=0.413$.}
\label{FigS_entropy}
\end{figure}

The multiplicity $\Omega$, the total number of valid tiling configurations, is the configuration-space volume. Elementary flips connect all rhombus tilings inside any hole-free (simply connected) polygonal boundary~\cite{Kenyon1993}; consequently, a BFS from any single tiling enumerates the entire configuration space. We validate the enumeration against exact known counts: Widom et al. reported $\Omega =62$ and $16{,}832{,}230$ for the high-symmetry boundaries of systems 1 and 5, respectively~\cite{widom2005randomII}; our enumeration reproduces both values exactly. As an independent cross-check, we perform a brute-force geometric enumeration of admissible interior vertex combinations for systems 1 and 2; it yields 62 and 123 tilings, respectively, matching the BFS result. Edge counts and $\Omega$ for the other systems have not been reported previously and thus cannot be independently checked.

Across 65 systems, $\Omega$ collapses onto a single exponential curve $\Omega\sim e^{c' N_{\mathrm{total}}}$ with $c'\simeq 0.413$ (Fig.~\ref{FigS_entropy}); the small scatter around this fit across widely different boundary geometries indicates that the configurational entropy per tile is a robust, boundary-insensitive property.

\section*{Appendix D. Network structure analysis}

\subsection*{D.1. Spectral-density estimation}
For systems 4--5, direct diagonalization of either adjacency matrix $A$ or Laplacian $L$ becomes computationally intractable, so we estimate the spectra of $A$ using stochastic Lanczos quadrature (SLQ)~\cite{lin2016approximating} and compute the lowest eigenvalues of $L$ using an implicitly restarted Lanczos method. We also use SLQ to estimate the combinatorial Laplacian spectral density for system 4. The low eigenvalues used for the gap are obtained from the eigensolver. A Lanczos recurrence applied to random probe vectors generates low-dimensional tridiagonal projection matrices. Their quadrature weights approximate the spectral density of the original sparse adjacency matrix. Averaging over independent random probe vectors provides an accurate estimate without explicitly calculating individual eigenvalues.

\subsection*{D.2. Fractal measurements}
Exact minimum box covering is computationally intractable for large graphs~\cite{song2005self}, so we use a greedy algorithm with randomly sampled box centers. For cluster growing, we average over 100 randomly selected seed nodes per network. Here, $M_c(l_c)$ counts the number of configurations reachable from the seed within a graph distance of $l_c$ successive local flips.

\subsection*{D.3. Community detection}
We detect communities using the Parallel Louvain Method (PLM)~\cite{staudt2016networkit}, which iteratively moves nodes to increase modularity and then coarsens the graph. Because modularity optimization is heuristic, we perform 30 independent runs for each system and resolution $\gamma$ and find the partition with the highest modularity $Q$. For a community $c$, we compute its conductance $\varphi_c=E(c,\bar{c})/\min[\sum_{i\in c}k_i,\sum_{i\notin c}k_i]$, where $E(c,\bar{c})$ is the number of edges leaving the community~\cite{chung1997spectral}. Lower $\varphi_c$ indicates weaker external connectivity.

\section*{Appendix E. Null networks}
To test whether the network's global organization influences dynamics and topology beyond what each node's degree dictates, we build degree-preserving null networks by repeatedly rewiring pairs of edges~\cite{maslov2002specificity}: we pick two edges $(a,b)$ and $(c,d)$ between four different nodes, rewire them to $(a,d)$ and $(c,b)$, and reject the swap if it creates a duplicate edge or disconnects the graph. Each accepted rewiring preserves every node's degree and the total edge count. We perform $\mathcal{O}(E)$ attempted rewirings and generate 20 independent null networks per system. The null networks preserve the degree of every node, but destroy the specific organization of phason-flip pathways. They therefore serve as a maximally randomized baseline: any structural feature present in the real network but absent in the null ensembles cannot be explained by the degree sequence alone.

\begin{figure}[!tbp]
\centering
\includegraphics[trim=47 46 20 29,clip,width=\columnwidth]{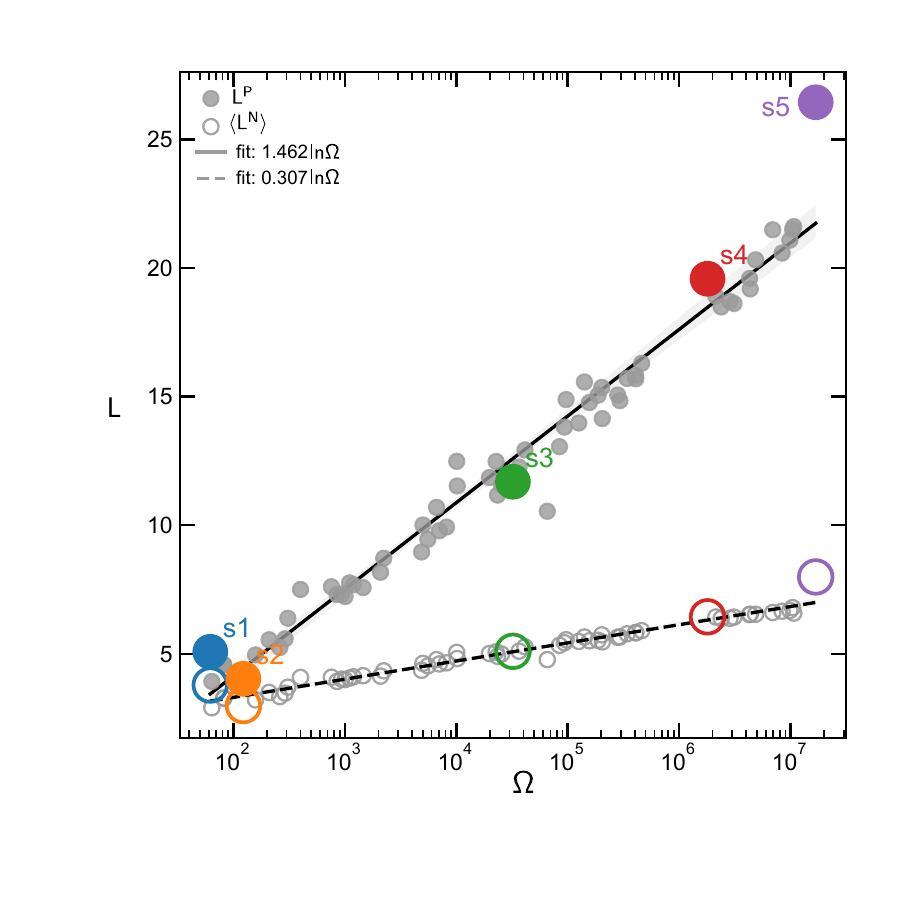}
\caption{Small-world diagnostics for the configuration-space networks of 65 Penrose systems. Mean shortest-path length $L$ versus total node number $\Omega$. Filled symbols: $L^{\mathrm{P}}$ for Penrose networks. Open symbols: degree-preserving null-network average $\langle L^{\mathrm{N}}\rangle$. Colors distinguish systems s1--s5; gray symbols denote the other 60 systems. The solid line is the logarithmic fit to $L^{\mathrm{P}}$ with slope $1.462$ (i.e., $L^{\mathrm{P}}\sim 1.462\ln\Omega$); the dashed line is the logarithmic fit to $\langle L^{\mathrm{N}}\rangle$ with slope $0.307$ (i.e., $\langle L^{\mathrm{N}}\rangle\sim 0.307\ln\Omega$). Both follow logarithmic growth with $\Omega$, but $L^{\mathrm{P}}\gg \langle L^{\mathrm{N}}\rangle$.}
\label{FigS_L}
\end{figure}

\section*{Appendix F. Random-walk dynamics}
The Laplacian can be written as $L=(\bar{k}I-A)+(D-\bar{k}I)$. Although the relative degree fluctuations vanish on the scale of the mean degree [$\operatorname{std}(k)/\bar{k}\to0$], the absolute degree fluctuations $\operatorname{std}(k) \sim \bar{k}^{1/2}$ remain much larger than the small spectral gap $\mu_2 \ll 1$. Consequently, the perturbation $D-\bar{k}I$ cannot be neglected at the low-lying spectral edge, and the Gaussian-like adjacency bulk alone does not determine the spectral gap. We therefore compute the lowest Laplacian eigenvalues directly via an implicitly restarted Lanczos method~\cite{calvetti1994implicitly} with a convergence tolerance of $10^{-3}$.

\begin{figure}[!tbp]
\centering
\includegraphics[trim=34 36 20 22,clip,width=\columnwidth]{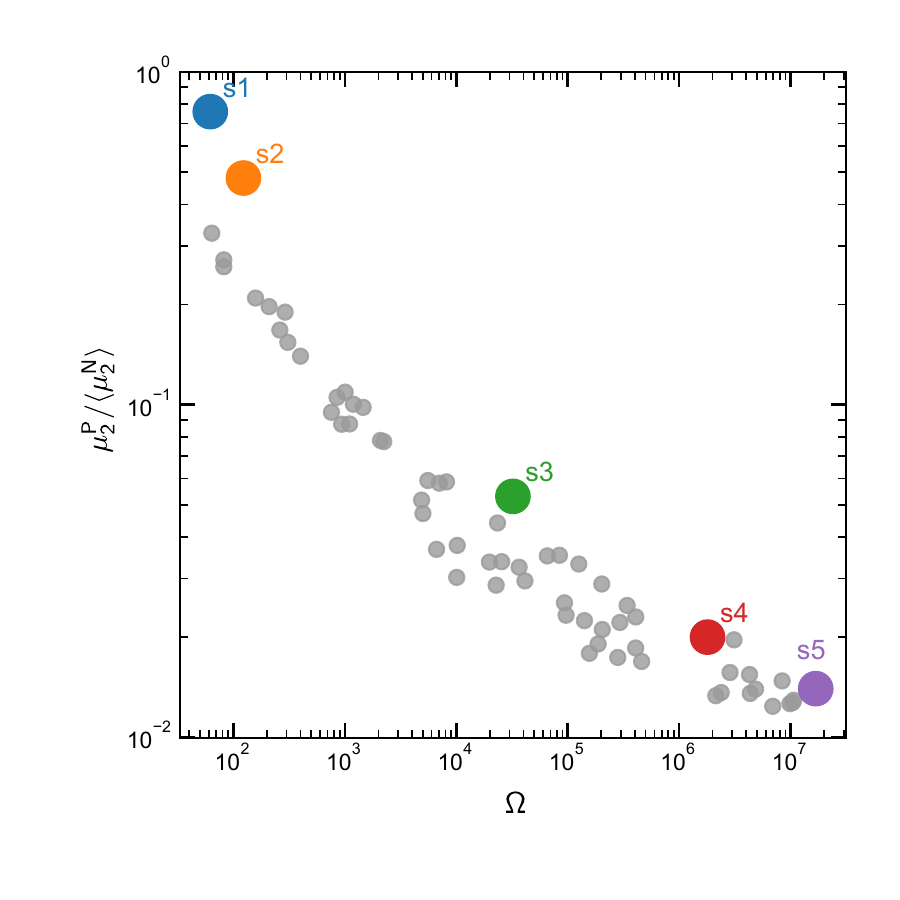}
\caption{$\mu_2^{\mathrm{P}}/\langle\mu_2^{\mathrm{N}}\rangle$ versus $\Omega$, i.e., the ratio of the two curves in Fig.~\ref{Fig3}(c) of the main text.}
\label{FigS3}
\end{figure}

For each of the 60 asymmetric-boundary systems, we keep the community partition fixed and initialize walkers uniformly over all nodes in each of five independent runs of 50,000 walkers. Walkers evolve according to the continuous-time random walk defined in the main text; a walker escapes on its first jump outside its initial community. We estimate $\tau_s$ (defined in the main text) as the time by which a fraction $(1-1/e)$ of all walkers have escaped.

\section*{Appendix G. Real-space phason activity map}

The discrete activities $\sigma_K^{(c)}$ are interpolated from their fixed positions $\mathbf{r}_K$ into a continuous map using a Nadaraya--Watson kernel estimator,
\begin{equation}
\Phi_c(\mathbf{x}) =
\frac{\sum_K \sigma_K^{(c)} G(\mathbf{x},\mathbf{r}_K)}
{\sum_K G(\mathbf{x},\mathbf{r}_K)},
\end{equation}
with $G(\mathbf{x},\mathbf{y}) = \exp[-|\mathbf{x}-\mathbf{y}|^2/(2h^2)]$. The denominator normalizes the kernel weights, establishing $\Phi_c(\mathbf{x})$ as a locally weighted activity field rather than a vertex density map. For each of the eight largest communities of system 4, we evaluate $\Phi_c(\mathbf{x})$ from $10^4$ sampled configurations [Fig.~\ref{Fig3}(g) of the main text]. These communities contain $85{,}576$ to $116{,}707$ nodes.

\section*{Appendix H. Communities in perpendicular space}
Each vertex in a Penrose tiling carries a five-dimensional integer index $K \in \mathbb{Z}^{5}$, which splits into a two-dimensional projection onto real space and a three-dimensional projection onto perpendicular space. The perpendicular space is hidden from direct view but encodes the tiling's structural order. For each configuration, we project all vertex indices onto perpendicular space, producing a discrete field $x^\perp$.

To compare configurations, we interpolate the perpendicular-space field onto a fixed grid using Gaussian weights with a bandwidth equal to $0.25$ of the system diameter. We then compute Euclidean distances between the coarse profiles for pairs of configurations within the same community and across different communities. Systems 1--3 use their complete enumerated configuration sets. For systems 4 and 5, we sample up to $10^{4}$ configurations from each of the 23 and 31 communities (yielding $2.30 \times 10^{5}$ and $3.10 \times 10^{5}$ configurations in total, respectively). We then compute the ratio of the mean inter-community distance to the mean intra-community distance. This ratio tests whether configurations from different communities are more widely separated in perpendicular space than configurations within the same community.

Configurations from different communities are consistently farther apart than configurations within the same community. The ratios of mean inter-community to mean intra-community distance are $2.02$, $1.59$, $1.41$, $1.51$, and $1.58$ for systems 1--5, respectively. All ratios exceed 1, demonstrating that the perpendicular-space separation is systematic across systems rather than a consequence of random community assignments. Thus, communities are not uniformly mixed in perpendicular space, but occupy distinct regions of this higher-dimensional description. The microscopic origin of the sparse inter-community connections remains to be established.

\section*{Movie S1}
Real-space phason flips (left) and the corresponding walk through the configuration-space network (right), illustrating main text Fig.~\ref{Fig1}(b--d). Each flip in the tiling corresponds to traversing one edge between configurations.

\interlinepenalty=10000
\linespread{0.96}\selectfont
\bibliography{references}

\end{document}